\documentclass[aps, twocolumn]{revtex4}
\usepackage{bm}
\usepackage{amsmath}
\usepackage{upgreek}
\usepackage{hyperref, cleveref}
\usepackage[english]{babel}
\usepackage[utf8]{inputenc}
\usepackage[colorinlistoftodos, color=green!40, prependcaption]{todonotes}
\begin{document}

\title{Energy dependence of particle production, flow dynamics, and particle-number fluctuations in Au+Au collisions at RHIC}

\author{Gauri Devi$^{1}$\footnote{gauridevi@iitbhilai.ac.in}, Sunidhi Saxena$^{2}$\footnote{sunidhisaxena@bhu.ac.in}, and B. K. Singh$^2,^3$\footnote{bksingh@bhu.ac.in}}
 \affiliation{$^{1}$ Department of Physics, Indian Institute of Technology Bhilai, Kutelabhata, Durg, 491002, Chhattisgarh, India
\\ $^{2}$ Department of Physics, Institute of Science, Banaras Hindu University (BHU), Varanasi 221005, India 
\\ $^{3}$ Discipline of Natural Sciences, PDPM Indian Institute of Information Technology, Design \& Manufacturing, Jabalpur 482005, India }
%\date{\today}

%\linenumbers

\begin{abstract}
\noindent
The production of multi-strange ($\phi$ and $\Omega$) particles in Au+Au collisions at $\sqrt{s_{NN}} =$ 11.5 - 200 GeV  within HYDJET++ framework is systematically investigated to explore the beam-energy dependence in relativistic heavy-ion collisions. The nuclear modification factor, $R_{cp}$, elliptic flow, $(v_2)$ of strange hadrons is analyzed to examine the evolution of collective behavior and the freeze-out characteristics of the expanding medium. Additionally, the study focuses on  differences between cumulants of meson versus baryon number distribution and non strange versus strange number distribution. The model results reproduce the overall experimental trends across the RHIC Beam Energy Scan. Further, the energy dependence of the flow observables demonstrates a gradual enhancement of collective motion with increasing collision energy, providing evidence for the stronger development of partonic collectivity in the produced medium. Fluctuations observations describe well particle production and matter- antimatter asymmetry at lower RHIC energies. The HYDJET++ model provides additional constraints on the freeze-out dynamics, parton energy loss, and transport properties of hot and dense QCD matter created during collisions. %We also discuss the quantative and qualtative effect of jet quenching phenomena at lower RHIC BES energies.
\end{abstract}

\maketitle
\textbf{Comment: \textcolor{blue}{Submitted to Physical Review C (Letter:CXR1083); currently under revision.}}
\section{Introduction}
\label{Introduction}
The main motivation of this study is to investigate the energy dependence of multi-strange particle production in relativistic heavy-ion collisions  in order to explore the properties of strongly interacting matter described by quantum chromodynamics (QCD). At high temperatures and energy densities, QCD predicts the formation of a quark–gluon plasma (QGP), where quarks and gluons become deconfined. Studying multi-strange hadrons provides valuable insights into the evolution of the QGP and the transition from confined hadronic matter to deconfined partonic matter, governed by QCD confinement and asymptotic freedom~\cite{Niida:2021wut,Aichelin:2010ed}.\\
%The effect of the pre-equilibrium phase might be more significant for low-energy nuclear collisions, in case of Au+Au collisions at RHIC energy simulations show that larger equilibration duration while in case of Pb+Pb collisions at LHC energy simulations show that  shorter pre-equilibrium duration indicate a comparatively diminished influence of early-time non-equilibrium dynamics~\cite{Das:2015aga}. Hence, this stage is particularly relevant at lower RHIC energies, where the reduced initial energy density and temperature lead to a delayed thermalization time and consequently a longer-lived pre-equilibrium, non-thermal phase. As a result, heavy quarks interact with a medium that is far from equilibrium for a significant fraction of the system’s lifetime, making their final-state observables especially sensitive to early-time dynamics~\cite{Das:2015aga}.
In addition, $\phi$-meson and strange hyperons are unique probes of QGP and critical phase conditions at RHIC BES and LHC energies~\cite{STAR:2017sal,STAR:2008bgi,STAR:2015rxv, STAR:2015vvs,Devi:2025rol,Devi:2024cxy}.  Because the large number of strange hyperons produced in one single heavy ion collision and their small hadronic interaction cross-section play the effective role in early stage evolution. These provided opportunities to investigate partonic flow effect in QGP dynamics, strangeness production, and hyperon-nucleon, hyperon-hyperon interaction through correlation measurements.STAR was measured the p-$\Omega$ correlation from p+p and Au+Au collisions~\cite{STAR:2018uho}.% At lower energies, ... \\

A single observable or probe is insufficient to provide a comprehensive understanding of the evolution and properties of QGP, as different probes are sensitive to different aspects of the medium. Therefore, a multi-observable approach is essential to investigate the QGP and obtain complementary information about its properties, collective dynamics, and evolution. In this work, we employ  three complementary probes: particle production and collective flow, jet quenching, and event-by-event fluctuations of conserved quantities. \\
 First, particle production and collective flow provide important insights into the evolution and dynamical properties of the QGP. The transverse momentum (\(p_T\)) spectra and elliptic flow (\(v_2\)) of identified hadrons are particularly useful for investigating particle production mechanisms, collective expansion, and freeze-out dynamics~\cite{Shi:2016elm,STAR:2019bjj,STAR:2013ayu,Devi:2025rol}.  The STAR and PHENIX experiments~\cite{STAR:2006egk,PHENIX:2011rvu} are designed to investigate nuclear collisions with a wide variety of probes, focusing primarily on those produced particles (especially (multi-) strange hadrons) in the early stages of the collision.
\\
Second, jet quenching provides information about the properties of the hot and dense QGP medium through the energy loss of high-energy partons. Of particular interest are the products of parton scatterings with large momentum transfer (hard scatterings). In heavy-ion collisions, these energetic partons traverse the hot and dense medium and lose energy through interactions with its constituents and give energy low momentum particles and form a jet, a phenomenon known as a jet quenching~\cite{Zapp:2008gi}. This medium-induced energy loss can suppress high-\(p_T\) particle production relative to proton–proton collisions or appropriately scaled peripheral heavy-ion collisions. The central-to-peripheral nuclear modification factor, \(R_{CP}\), is therefore an important observable for investigating jet quenching and the medium's influence on hard parton production.\\
 Third, event-by-event fluctuations of conserved quantities, such as net electric charge (\(Q\)), baryon number (\(B\)), and strangeness (\(S\)), provide important insights into the QCD phase transition and the properties of strongly interacting matter. These conserved quantities can be investigated experimentally through event-by-event fluctuations in net-particle multiplicities. In particular, net-charged particle, net-proton ($\Delta p$), net-$\Lambda$ ($\Delta \Lambda$),  and net-kaon ($\Delta K$)  multiplicities are commonly used as proxies for net electric charge (\(\Delta Q\)), net-baryon number (\(\Delta B\)), and net-strangeness (\(\Delta S\)), respectively. Although these observables provide valuable information about the underlying conserved-charge fluctuations, their interpretation is subject to limitations arising from the incomplete acceptance of the detector, particle identification, and the fact that the measured particles do not fully represent the corresponding conserved quantum numbers. Such fluctuation measurements are particularly relevant to the RHIC Beam Energy Scan (BES) program, which explores the QCD phase diagram over a range of collision energies and investigates possible signatures of the phase transition and the critical point~\cite{STAR:2020ddh,STAR:2010mib,Thader:2016gpa,Xu:2016hxf,STAR:2021iop}.\\
 For this, we simulate the Au+Au collisions at 11.5-200 GeV energies using the HYDJET++ model. This paper is organized as follows: Section~\ref{model} provides a brief description of the HYDJET++ model~\cite{Lokhtin:2008xi,Lokhtin:2005px,Devi:2024cxy,Devi:2024uis,Singh:2023bzm,Devi:2023wih}. Section~\ref{Results} A is quantified the jet quenching effect through $R_{CP}$ as a function of $p_T$. Section~\ref{Results} B  describes the elliptic flow ($v_2$ ) as a function of $p_T$~\cite{STAR:2008bgi,STAR:2015rxv} and centrality (\%). Additionally, it discusses charged particles flow mass ordering phenomena at (0-10\%) centrality interval.  Section~\ref{Results} C describes event-by-event the net-kaon ($\Delta K$) ,net-proton ($\Delta p$), and net-$\Lambda$ ($\Delta \Lambda$)  multiplicities ($\Delta N_{K, p, \Lambda} = N_{K^{+}, p,\Lambda} - N_{K^{-},\overline{p}, \overline{\Lambda}} $) to obtain the net-kaon ($\Delta K$) , proton, and hyperon distribution~\cite{STAR:2010mib,Thader:2016gpa,Xu:2016hxf,STAR:2020ddh}.  Finally, section \ref{conclusion} summarizes our findings, enabling the study of energy dependence.
  
\begin{figure*}
    \centering
    \includegraphics[width=0.7\linewidth]{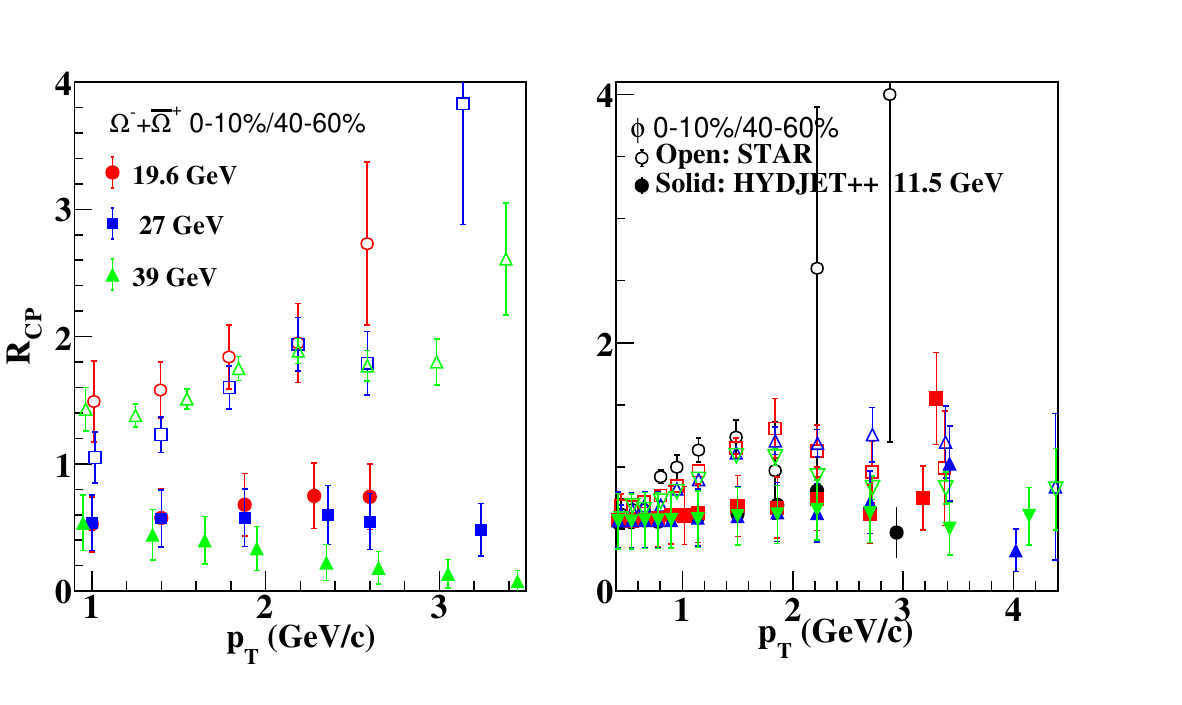}
    \caption{$R_{CP}$ of particles  (\textbf{left panel: $\Omega$, right panel: $\phi$}) as a function of $p_{T}$ for Au+Au collisions. The black, red, blue, and green color markers (Solid: HYDJET++ and Open: STAR~\cite{STAR:2019bjj}) represent $\sqrt{s_{NN}}= 11.5,\ 19.6,\ 27\,$ and 39 GeV, respectively.}\label{fig1}
   
\end{figure*}
   \begin{figure*}
    \centering
    \includegraphics[width=0.8\linewidth]{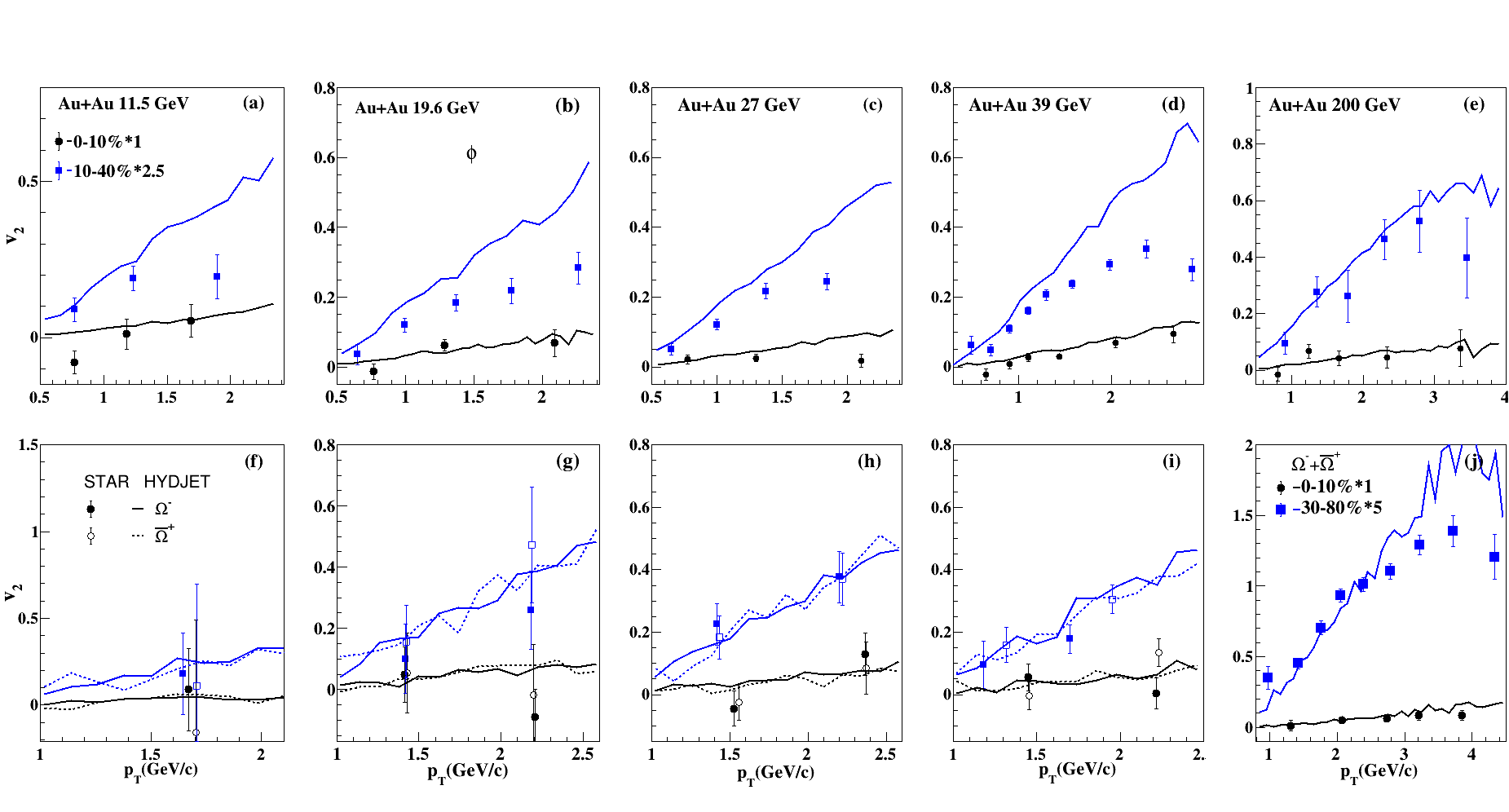}
    \caption{$v_2$ of $\phi$-meson (\textbf{a-e})and $\Omega$-baryon (\textbf{f-j}) as a function of $p_{T}$ from Au+Au collisions at $\sqrt{s_{NN}}= 11.5-200$ GeV~\cite{STAR:2013ayu}.}\label{fig2}
  \end{figure*} 
\begin{figure*}
    \centering
    \includegraphics[width=0.8\linewidth]{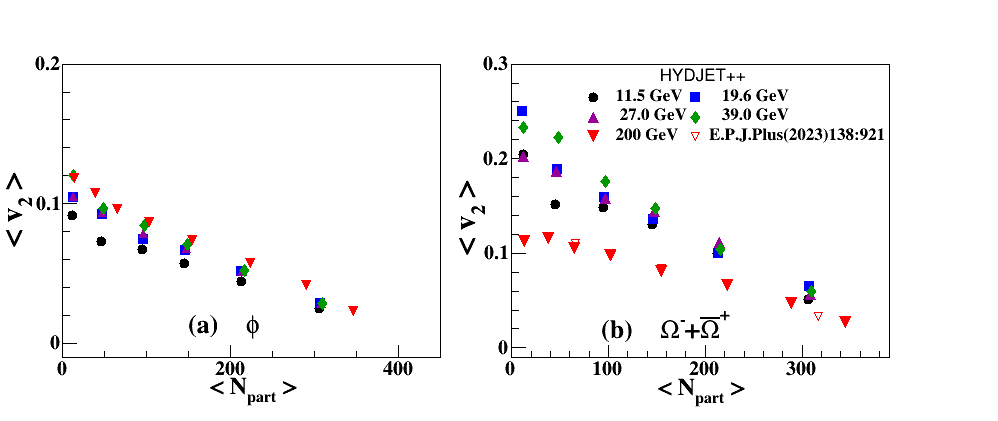}
    \caption{Centrality dependent $v_2$ of $\phi$-meson and $\Omega$-baryon as a function of $p_{T}$ from Au+Au collisions at $\sqrt{s_{NN}}= 11.5-200$ GeV~\cite{Devi:2023wih}.}\label{fig3}
  \end{figure*} 
\section{HYDJET++ Model Framework}
\label{model}
The particle production in the present study is simulated using the HYDJET++ event generator ~\cite{Lokhtin:2005px, Lokhtin:2008xi, Devi:2025rol}. The model describes relativistic heavy-ion collisions through two complementary components: a soft component associated with thermal particle production from the collectively expanding medium and a hard component describing particles originating from hard nucleon–nucleon interactions, including the effects of partonic energy loss~\cite{Lokhtin:2005px,Saxena:2025sys,Devi:2024uis,Devi:2024cxy,Singh:2023bzm,Saxena:2026fkz}.

The thermodynamic and collective properties of the soft component are characterized by the chemical and thermal freeze-out conditions together with the longitudinal and transverse collective expansion of the system. The hard component accounts for high-\(p_{\mathrm{T}}\) particle production from hard partonic processes and incorporates medium-induced energy loss before hadronization. A detailed description of the HYDJET++ framework and the determination of its model parameters can be found in our previous work~\cite{Devi:2025rol}.\\

In the present analysis, we retain the same set of HYDJET++ model parameters and freeze-out conditions as adopted in our previous study~\cite{Devi:2025rol}. Thus, no additional tuning of the model parameters is performed. This consistent parameterization allows us to investigate the new observables like collective flow, jet quenching, and cumulant study of meson versus baryon number distribution as well as non strange versus strange number distribution phenomena and directly assess the extension of our previous results~\cite{Devi:2025rol}.\\

  %new wrteup
  %\begin{table*}
    % \centering
     
     %\begin{tabular}{|c|c|c|c|c|c|c|c|c|c|c|}%{|c|cc|cc|cc|cc|cc|}
    % \hline
     % \textbf{Energies (GeV)} & \multicolumn{2}{c|}{\textbf{11.5}} & \multicolumn{2}{c|}{\textbf{19.6}} & \multicolumn{2}{c|}{\textbf{27}} & \multicolumn{2}{c|}{\textbf{39}} & \multicolumn{2}{c|}{\textbf{200}} \\
   %\hline
  % \textbf{Centrality (\%)} & \textbf{$N_{\text{part}}$} & \textbf{$N_{\text{coll}}$} & \textbf{$N_{\text{part}}$} & \textbf{$N_{\text{coll}}$} & \textbf{$N_{\text{part}}$} & \textbf{$N_{\text{coll}}$} & \textbf{$N_{\text{part}}$} & \textbf{$N_{\text{coll}}$} & \textbf{$N_{\text{part}}$} & \textbf{$N_{\text{coll}}$} \\
   
       %  \end{tabular}
    %\caption{Au+Au collisions at $\sqrt{s_{NN}}$= 11.5-200 GeV.}\label{tab:my_label}
 %\end{table*}

\section{Results and Discussions}
\label{Results}
\subsection{ Nuclear modification factor ($R_{CP}$) vs $p_{T}$  at various energies}
In this section, we have described that the jet quenching effect during lower energies due to mesonic and baryonic particles production. We have quantified this effect through nuclear modification factor $R_{CP}$ that ratios of particle yield at central to peripheral scaled by corresponding average number of binary collisions within a specific centrality class. This factor is more useful and validate in HYDJET++ model to quantify jet quenching effect since HYDJET++ is not applicable for p+p collisions. Here, we  adopted particle yield and number of binary collisions as a input for $R_{CP}$ from our published results and datas from Gauri Devi, et al.,~\cite{Devi:2025rol}. ~\Cref{fig1}, shows the nuclear modification factor ($R_{CP}$) results as a function of transverse momentum ($p_T$) for Au+Au collisions at different collision energies. \Cref{fig1} (left) displays the $\Omega^{-}$ HYDJET++ results. These results follow the qualitaively same pattern as STAR experiment data~\cite{STAR:2019bjj} but quantatively under-predict the STAR data due to perfectly unmatched particle yield of $\Omega$-baryon~\cite{Devi:2025rol}. \Cref{fig1} (right) displays the $\phi$ HYDJET++ results corresponding to STAR experiment data at 11.5, 19.6, 27, and 39 GeV with the centrality ratio \(0\text{--}10\%/40\text{--}60\%\),  respectively. The \(R_{CP}\) values at \(\sqrt{s_{NN}}=19.6,\ 27,\) and \(39\) GeV remain close to unity over the investigated \(p_T\) range, with a relatively weak dependence on \(p_T\). %In contrast, the \(11.5\) GeV results show substantially smaller \(R_{CP}\) values and a decreasing trend with increasing \(p_T\). The observed differences should be considered together with the different centrality selections used at the respective collision energies.
\subsection{ Elliptic flow vs $p_{T}$ and $N_{part}$}
\Cref{fig2} shows the elliptic flow of $\phi$ and $\Omega$ hadrons as a function of $p_T$ and centrality. Towards higher to lower energies, both particles show a deviation and over prediction to experiment data~\cite{STAR:2013ayu} at high $p_T$. This deviation occurs due to jet production with the variation of beam scan energy and flavour creation~\cite{STAR:2013ayu}.\\ We have also fitted the $v_2$ from function for baryon and meson separately by equation (1) from article  ~\cite{STAR:2015rxv,STAR:2004jwm}.We have also fitted ratio (baryon to meson)~\cite{STAR:2015rxv}.
\Cref{fig3} shows the integrated $v_2$($<v_2>$) of $\phi$ and $\Omega$ particles and follows the increasing trend with increased centrality (i.e, toward mid peripheral collision). $\phi$ and $\Omega$ particles follow the same trend with centrality and towards increases $<v_2>$ with increasing centrality.\\

\begin{figure*}
    \centering
    \includegraphics[width=0.8\linewidth]{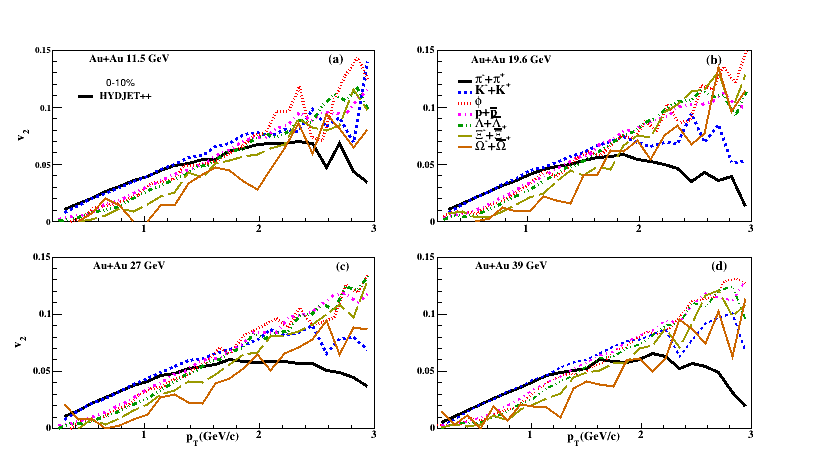}
    \caption{Mass ordering of $v_2$ as a function of $p_T$ from Au+Au collisions at $\sqrt{s_{NN}}= 11.5-39$ GeV.}\label{fig4}
   
\end{figure*}

\Cref{fig4} shows the mass ordering behavior at lower to higher energies. The behavior is well described by the HYDJET++ model. At lower energies, due to less heavy flavour statistics, $\Omega$ shows more fluctuations in flow. Similar to higher energies, at lower energies, $\phi$ does not follow the mass ordering with proton due to less hadronic interactions~\cite{Devi:2024cxy}.

\begin{figure*}
    \centering
    \includegraphics[width=0.75\linewidth]{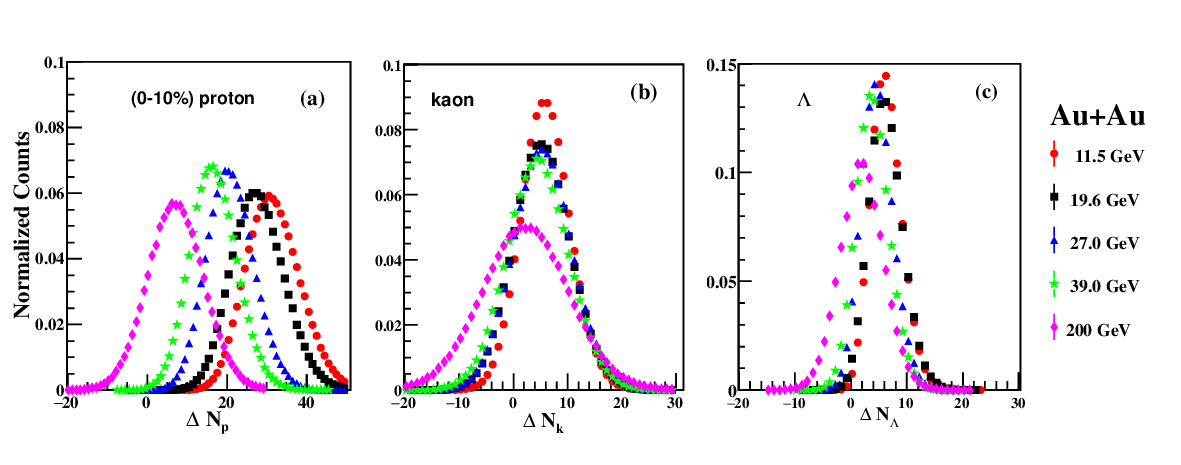}
    \caption{Normalized counts as a function of net kaons, net protons, and net $\Lambda$ corresponding (0-10\%) centrality interval from Au+Au collisions at $\sqrt{s_{NN}}= 11.5-200$ GeV.}\label{fig5}
   
\end{figure*}

\begin{figure*}
    \centering
    \includegraphics[width=1.05\linewidth]{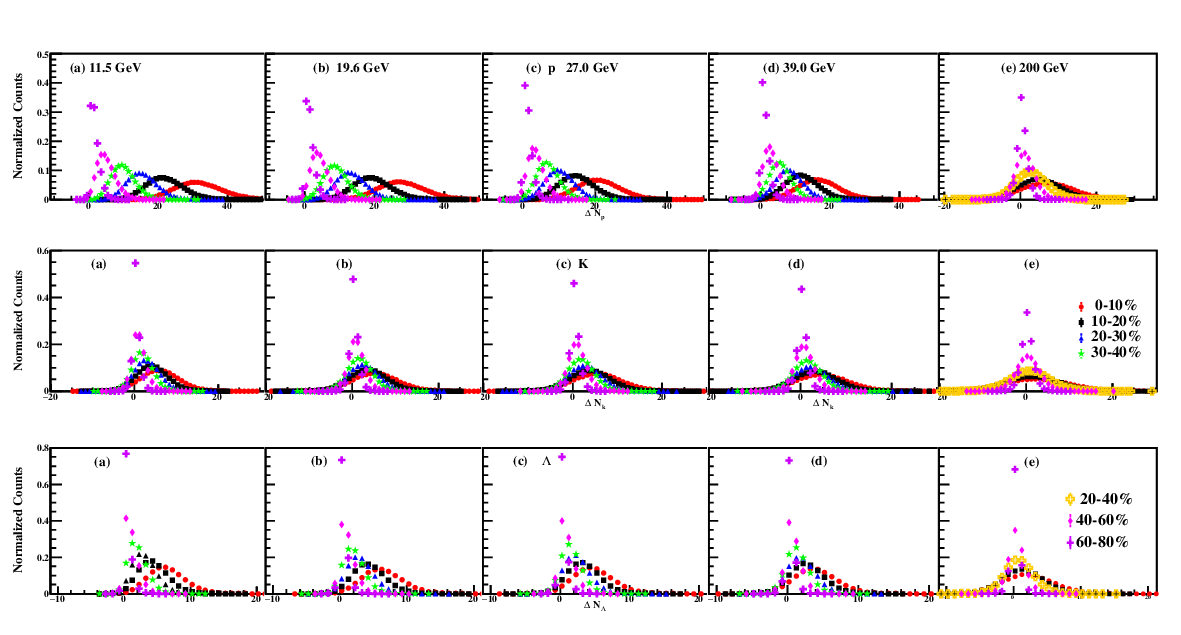}
    \caption{Normalized counts as a function of net kaons, net protons, and net $\Lambda$  corresponding various centrality intervals from Au+Au collisions at $\sqrt{s_{NN}}= 11.5-200$ GeV.}\label{fig6}
   
\end{figure*}
\subsection{proton, kaon, and $\Lambda$ number cumulants versus energies}
\Cref{fig5,fig6} show the fluctuation results reproduced by HYDJET++ model at RHIC BES energies, which follow a pattern similar to that observed in experimental data and other model results~\cite{STAR:2010mib,Thader:2016gpa,Xu:2016hxf,STAR:2020ddh}. \Cref{fig5} displays the comparative study of net-proton ($\Delta p$) \textbf{(a)}, net-kaon ($\Delta K$)  \textbf{(b)}, net-$\Lambda$ ($\Delta \Lambda$) \textbf{(c)}  multiplicity  at various energies. \Cref{fig5}(a) illustrates number of protons produced greater than antiprotons with central collisions towards lower energies and breaks the matter-antimatter symmetry that is also visible same in proton and anti-proton momentum spectra by experimentally and by HYDJET++ in figure.1 on previous articles~\cite{Devi:2025rol}. While in \cref{fig5}(b) and (c), other strange particles show lesser matter-antimatter asymmetry (particle production is less time greater than anti-particle) but less fluctuations with energy variation. We can also observe mean and deviation through spectral peak and spectral width that play the important role in fluctuations explanation. It is also helpful to the calculation of higher moments and their ratios directly like mean ($M$) reflects first moment $c_{1}$, square of deviation ($\sigma^{2}$) reflects variance and second moment $c_{2}$, and $\frac{\sigma^2}{M}$ (where, $\frac{\sigma^2}{M}$= $\frac{c_2}{c_1}$ ).  ~\Cref{fig5} (a), (b), and (c) illustrate the particle-species dependence of the spectral width. Protons exhibit a broader distribution (larger \(c_2\) values), indicating stronger fluctuations. particles show a decreasing trend in spectral width, suggesting weaker fluctuations. Furthermore, the variance (\(c_2\)) for kaons and \(\Lambda\) particles remains relatively small or nearly constant with increasing collision energy.\\
\Cref{fig6} reflects the nucleons collisions geometry dependence fluctuations and follow the increasing pattern and same experimental pattern for proton~\cite{STAR:2021iop} in matter-antimatter asymmetry toward central collisons for all particles. The net \(\Delta N\) distributions become broader, more symmetric, and more closely resemble a Gaussian shape in central collisions than in peripheral collisions. Furthermore, the distribution shapes exhibit a dependence on the collision energy, \(\sqrt{s_{NN}}\)~\cite{STAR:2010mib,Thader:2016gpa,Xu:2016hxf,STAR:2020ddh}.\\
%Further, these obsevations movitate us to study higher moments and their ratios like $c_{3}$, $c_{4}$, skewness $(S)=\frac{c_3}{c_2{3/2}}$, $ S\sigma =\frac{c_3}{c_2}$, and so on*/.

\section{Conclusion}
\label{conclusion}
 We compare the HYDJET++ model predictions with experimental data to gain insights into the underlying mechanisms of particle production and to assess the validity of the model. The results presented in this study may also provide useful guidance for selecting appropriate input parameters in future investigations, particularly in cases where experimental data are limited.
In this paper, we observed the flow dynamics, jet quenching effect and cumulunts correlations from Au+Au collisions at $\sqrt{s_{NN}}= 11.5-200$ GeV. \\
Moreover, by analyzing the jet quenching through $R_{CP}$, fluctuations of different conserved quantum numbers and anisotropic flow patterns with mass ordering effect across various beam energies, we can provide more comprehensive insights into the QGP medium's evolution and the mechanisms governing multi-strange particle production in heavy-ion collisions.\\
Following the study of multi-strange particle production at lower RHIC energies, future investigations could extend to the role of the pre-equilibrium phase in heavy-quark dynamics. The influence of early-time non-equilibrium evolution may be more significant at lower collision energies, where simulations of Au+Au collisions at RHIC indicate a longer equilibration timescale than in Pb+Pb collisions at LHC energies. Further, conserved charge, conserved baryon number, and conserved strangeness number observations motivate us to study higher moments and their ratios like $c_{3}$, $c_{4}$, skewness $(S)=\frac{c_3}{c_2{3/2}}$, susceptibility ($\chi$), $ S\sigma =\frac{c_3}{c_2}$, and so on.
The resulting sensitivity of heavy-quark observables to the pre-equilibrium medium could provide complementary insights into the early evolution of strongly interacting matter. Therefore, future studies of heavy-quark energy loss and transport in the RHIC BES energy range, alongside multi-strange hadron production, may help clarify the interplay between early-time non-equilibrium dynamics and the subsequent QGP evolution.
\section{Acknowledgements}
BKS gratefully acknowledges the financial support provided by the BHU Institutions of Eminence (IoE) Grant No. 6031, Govt. of India. GD acknowledges financial support provided by IBITF IIT Bhilai, grant no. 2015900, Govt. of India. SS acknowledges financial support from the University Grants Commission (UGC) under the research fellowship scheme for central universities.


\begin{thebibliography}{65}
\bibitem{Aichelin:2010ed}
J.~Aichelin and K.~Werner,
``Is the centrality dependence of the elliptic flow $v_2$ and of the average $ <p_T> $ more than a Core-Corona Effect?,''
Phys. Rev. C \textbf{82} (2010), 034906
doi:10.1103/PhysRevC.82.034906.

%\cite{Niida:2021wut,Aichelin:2010ed}
\bibitem{Niida:2021wut}
T.~Niida and Y.~Miake,
``Signatures of QGP at RHIC and the LHC,''
AAPPS Bull. \textbf{31} (2021) no.1, 12
doi:10.1007/s43673-021-00014-3.
%[arXiv:2104.11406 [nucl-ex]].
%\cite{STAR:2015vvs}
\bibitem{STAR:2015vvs}
L.~Adamczyk \textit{et al.} [STAR],
``Probing parton dynamics of QCD matter with $\Omega$ and $\phi$ production,''
Phys. Rev. C \textbf{93} (2016) no.2, 021903
doi:10.1103/PhysRevC.93.021903.

%\cite{Devi:2025rol}
\bibitem{Devi:2025rol}
G.~Devi, S.~R.~Nayak and B.~K.~Singh,
``Particle production in Au+Au collisions at $\sqrt{s_{NN}}$ =11.5{\ensuremath{-}}200GeV using the HYDJET++ framework,''
Phys. Rev. C \textbf{114} (2026) no.1, 014916
doi:10.1103/5x7p-qk2l.
%[arXiv:2508.15259 [hep-ph]].
\bibitem{STAR:2017sal}
L.~Adamczyk \textit{et al.} [STAR],
``Bulk Properties of the Medium Produced in Relativistic Heavy-Ion Collisions from the Beam Energy Scan Program,''
Phys. Rev. C \textbf{96} (2017) no.4, 044904
doi:10.1103/PhysRevC.96.044904.

\bibitem{STAR:2008bgi}
B.~I.~Abelev \textit{et al.} [STAR],
``Measurements of phi meson production in relativistic heavy-ion collisions at RHIC,''
Phys. Rev. C \textbf{79} (2009), 064903.
%\cite{STAR:2015rxv}
\bibitem{STAR:2015rxv}
L.~Adamczyk \textit{et al.} [STAR],
``Centrality dependence of identified particle elliptic flow in relativistic heavy ion collisions at $\sqrt{s_{NN}}$=7.7\textendash{}62.4 GeV,''
Phys. Rev. C \textbf{93} (2016) no.1, 014907
doi:10.1103/PhysRevC.93.014907.
%[arXiv:1509.08397 [nucl-ex]].
%\cite{STAR:2008bgi,STAR:2015rxv}

%\cite{Devi:2024cxy}
\bibitem{Devi:2024cxy}
G.~Devi and B.~K.~Singh,
``Production of multistrange hadrons in Pb+Pb collisions at energies available at the CERN Large Hadron Collider using the HYDJET++ model,''
Phys. Rev. C \textbf{112}, no.3, 034907 (2025)
doi:10.1103/37rd-tcgd.

%\cite{STAR:2019bjj,STAR:2013ayu}
\bibitem{STAR:2019bjj}
J.~Adam \textit{et al.} [STAR],
``Strange hadron production in Au+Au collisions at $\sqrt{s_{NN}}$  = 7.7, 11.5, 19.6, 27, and 39 GeV,''
Phys. Rev. C \textbf{102} (2020) no.3, 034909
doi:10.1103/PhysRevC.102.034909.
%\cite{STAR:2013ayu}
\bibitem{STAR:2013ayu}
L.~Adamczyk \textit{et al.} [STAR],
``Elliptic flow of identified hadrons in Au+Au collisions at $\sqrt{s_{NN}}=$ 7.7-62.4 GeV,''
Phys. Rev. C \textbf{88} (2013), 014902
doi:10.1103/PhysRevC.88.014902.
%\cite{Shi:2016elm}
\bibitem{Shi:2016elm}
S.~Shi,
``An Experimental Review on Elliptic Flow of Strange and Multistrange Hadrons in Relativistic Heavy Ion Collisions,''
Adv. High Energy Phys. \textbf{2016} (2016), 1987432
doi:10.1155/2016/1987432.
\bibitem{STAR:2006egk} J.~Adams \textit{et al.} [STAR], Phys. Rev. Lett. \textbf{98} (2007), 062301 doi:10.1103/PhysRevLett.98.062301. %[arXiv:nucl-ex/0606014 [nucl-ex]].% experimental data xi,omega lamda 05,4060,6080 centrality RCP results and gamma s.
\bibitem{PHENIX:2011rvu} A.~Adare \textit{et al.} [PHENIX],
``Identified charged hadron production in $p+p$ collisions at $\sqrt{s}=200$ and 62.4 GeV,''
Phys. Rev. C \textbf{83} (2011), 064903
doi:10.1103/PhysRevC.83.064903.
%\cite{Zapp:2008gi}
\bibitem{Zapp:2008gi}
K.~Zapp, G.~Ingelman, J.~Rathsman, J.~Stachel and U.~A.~Wiedemann,
``A Monte Carlo Model for 'Jet Quenching',''
Eur. Phys. J. C \textbf{60} (2009), 617-632
doi:10.1140/epjc/s10052-009-0941-2.
%\cite{STAR:2010mib,Thader:2016gpa,Xu:2016hxf,STAR:2021iop}
\bibitem{STAR:2010mib}
M.~M.~Aggarwal \textit{et al.} [STAR],
``Higher Moments of net-proton ($\Delta p$)  Multiplicity Distributions at RHIC,''
Phys. Rev. Lett. \textbf{105} (2010), 022302
doi:10.1103/PhysRevLett.105.022302.
%[arXiv:1004.4959 [nucl-ex]].
%\cite{Thader:2016gpa}
\bibitem{Thader:2016gpa}
J.~Th{\"a}der [STAR],
``Higher Moments of Net-Particle Multiplicity Distributions,''
Nucl. Phys. A \textbf{956} (2016), 320-323
doi:10.1016/j.nuclphysa.2016.02.047.
%[arXiv:1601.00951 [nucl-ex]].
%\cite{Xu:2016hxf,STAR:2021iop}
\bibitem{Xu:2016hxf}
J.~Xu [STAR],
``Higher Moments of net-kaon ($\Delta K$)  Multiplicity Distributions at STAR,''
J. Phys. Conf. Ser. \textbf{779} (2017) no.1, 012073
doi:10.1088/1742-6596/779/1/012073.
%[arXiv:1611.07132 [hep-ex]].

%\cite{STAR:2020ddh}
\bibitem{STAR:2020ddh}
J.~Adam \textit{et al.} [STAR],
``Beam energy dependence of net- {\ensuremath{\Lambda}} fluctuations measured by the STAR experiment at the BNL Relativistic Heavy Ion Collider,''
Phys. Rev. C \textbf{102} (2020) no.2, 024903
doi:10.1103/PhysRevC.102.024903.
%[arXiv:2001.06419 [nucl-ex]].


%\cite{STAR:2021iop}
\bibitem{STAR:2021iop}
M.~Abdallah \textit{et al.} [STAR],
``Cumulants and correlation functions of net-proton, proton, and antiproton multiplicity distributions in Au+Au collisions at energies available at the BNL Relativistic Heavy Ion Collider,''
Phys. Rev. C \textbf{104} (2021) no.2, 024902
[erratum: Phys. Rev. C \textbf{111} (2025) no.2, 029902]
doi:10.1103/PhysRevC.104.024902.
%[arXiv:2101.12413 [nucl-ex]].
%\cite{Devi:2023wih}
\bibitem{Devi:2023wih}
G.~Devi, A.~Singh, S.~Pandey and B.~K.~Singh,
``Higher flow harmonics of strange hadrons in Au+Au collisions at  $\sqrt{s_{NN}}$  = 200 GeV and Pb+Pb collisions at $\sqrt{s_{NN}}$  = 2.76 TeV with HYDJET++ model,''
Eur. Phys. J. Plus \textbf{138} (2023) no.10, 921
doi:10.1140/epjp/s13360-023-04544-7.

\bibitem{Lokhtin:2008xi} I.~P.~Lokhtin, L.~V.~Malinina, S.~V.~Petrushanko, A.~M.~Snigirev, I.~Arsene and K.~Tywoniuk, Comput. Phys. Commun. \textbf{180} (2009), 779-799.%hydjet manual

\bibitem{Lokhtin:2005px} I.~P.~Lokhtin and A.~M.~Snigirev,
``A Model of jet quenching in ultrarelativistic heavy ion collisions and high-$p(T)$ hadron spectra at RHIC,''
Eur. Phys. J. C \textbf{45} (2006), 211-217
doi:10.1140/epjc/s2005-02426-3.

\bibitem{Singh:2023bzm}
A.~Singh, P.~K.~Srivastava, G.~Devi and B.~K.~Singh,
``Production and enhancement of (multi-) strange hadrons in Au+Au collisions at $\sqrt{s_{NN}}$ =200 GeV RHIC energy and Pb+Pb collisions at $\sqrt{s_{NN}}$ =2.76 TeV LHC energy,''
Phys. Rev. C \textbf{107} (2023) no.2, 024906
doi:10.1103/PhysRevC.107.024906.

\bibitem{Devi:2024uis}
G.~Devi, A.~Singh and B.~K.~Singh,
``p $_{T}$-spectra, nuclear modification factors ($R_{AA}$, and $R_{CP}$) of (multi-) strange hadrons in Au+Au collisions at $\sqrt{s_{NN}}$ = 200 GeV with HYDJET++,''
J. Phys. G \textbf{51} (2024) no.9, 095203
doi:10.1088/1361-6471/ad63c0.
%\cite{Saxena:2025sys}
%\cite{Saxena:2026fkz}
\bibitem{Saxena:2026fkz}
S.~Saxena, G.~Devi, R.~Gupta and A.~Kumar,
``Anisotropic flow of heavy hadrons in Au + Au collisions at $\sqrt{s_{NN}} =$ 200 GeV using HYDJET++ framework,''
Eur. Phys. J. Plus \textbf{141} (2026) no.5, 599
doi:10.1140/epjp/s13360-026-07813-3.
\bibitem{Saxena:2025sys}
S.~Saxena, R.~Gupta, G.~Devi and A.~Kumar,
``Heavy hadron production in Au+Au collisions at a center-of-mass energy of $\sqrt{s_{NN}}$=200 GeV,''
Phys. Rev. C \textbf{113}, no.1, 014905 (2026)
doi:10.1103/fj5b-fgv9.
%[arXiv:2505.03264 [hep-ph]].

%\cite{STAR:2004jwm}
\bibitem{STAR:2004jwm}
J.~Adams \textit{et al.} [STAR],
``Azimuthal anisotropy in Au+Au collisions at $\sqrt{s_{NN}}$ = 200-GeV,''
Phys. Rev. C \textbf{72} (2005), 014904
doi:10.1103/PhysRevC.72.014904.
%[arXiv:nucl-ex/0409033 [nucl-ex]].
%\cite{STAR:2018uho}
\bibitem{STAR:2018uho}
J.~Adam \textit{et al.} [STAR],
``The Proton-$\Omega$ correlation function in Au+Au collisions at $\sqrt{s_{NN}}$=200 GeV,''
Phys. Lett. B \textbf{790} (2019), 490-497
doi:10.1016/j.physletb.2019.01.055
[arXiv:1808.02511 [hep-ex]].


\end{thebibliography}
\end{document}